\documentclass[conference]{IEEEtran}
\IEEEoverridecommandlockouts
\usepackage{cite}
\usepackage{amsmath,amssymb,amsfonts}
\usepackage{amsthm}
\usepackage{graphicx}

\newtheorem{definition}{Definition}

\begin{document}

\title{A Post-Centric Authenticity Verification System for Countering Misinformation on Social Media\thanks{Accepted for presentation at the 10th International Conference on nformation and Computer Technologies (ICICT 2027), Honolulu, Hawaii, USA, March 10--12, 2027.}}

\author{
\IEEEauthorblockN{Kazumasa Omote\IEEEauthorrefmark{1}\IEEEauthorrefmark{2}, Masahiro Mimura\IEEEauthorrefmark{2}}
\IEEEauthorblockA{\IEEEauthorrefmark{1}University of Tsukuba, Tsukuba, Japan\\
\IEEEauthorrefmark{2}Social Path Co., Ltd., Japan\\
omote@risk.tsukuba.ac.jp}
}

\maketitle
\pagestyle{empty}

\begin{abstract}
Social networking services (SNSs) provide useful information. Malicious users can misrepresent who posted content by reposting or modifying existing material or by creating fake content. For example, it can be difficult to tell whether content about a public figure was posted from that person's own account. We propose a post-centric authenticity verification system for verifying the legitimate poster of SNS content. The system uses a post-centric provenance model in which the unit of identification is a combination of the platform, the poster's account, and the content. An environment-bound non-fungible token (NFT) records the association between the legitimate poster and the posting environment in an immutable Provenance Domain. A verifier can identify the corresponding NFT and check its association with the legitimate poster without knowing the token ID in advance. We evaluated the system on the XDC Network mainnet, a public layer-1 blockchain. With one NFT per content hash, the mean time from sending a lookup request to receiving the result was 228\,ms.
\end{abstract}


\section{Introduction}
\subsection{Background}
Social networking services (SNSs) are widely used to share information, and users post useful content daily. Content is easy to copy and repost, which has made unauthorized reuse and impersonation serious problems. In particular, there are increasing instances of images or statements by public figures being used without permission to make it appear that the figures themselves posted them \cite{SSWTL17}. Verifiers therefore need a reliable way to identify who legitimately posted content on an SNS.

Non-fungible tokens (NFTs) have attracted interest as a means of proving ownership and managing the provenance of digital content. The uniqueness of a token does not establish the uniqueness or legitimacy of the associated content. Multiple NFTs can be issued for the same content, and an unrelated third party can mint an NFT for it. The existence of an NFT alone therefore provides little basis for determining who legitimately posted the content. Authenticity verification on SNSs requires a way to establish the link between content and its poster \cite{SO25,WGW23}.

Conventional provenance management and authentication systems often depend on a particular server or administrator. This dependence creates risks such as a single point of failure, insider misconduct, and data tampering. A decentralized infrastructure that can operate independently of a particular entity is therefore preferable for verifying authenticity on SNSs.

\subsection{Related Work}
Digital signatures, digital watermarks, and provenance management techniques can help detect content tampering and trace how content was created \cite{BA24,FRBPZ23,EMHSFA21,Las25}. Researchers have also used blockchains and NFTs to make records of the ownership history and origin of content and digital assets difficult to alter \cite{AHX25,VAAOM25,RM25}. A separate line of work on misinformation detection on SNSs uses machine learning to analyze content and how it spreads \cite{SSWTL17,ZZ21}.

Several limitations remain. First, much of the work on provenance and NFTs uses content-centric models that identify the content or data itself. When multiple users post the same content, these models have difficulty determining which user made a given post \cite{BA24,FRBPZ23,AHX25,VAAOM25}. Second, misinformation detection studies mainly assess the factual accuracy of content or analyze propagation patterns. They do not explicitly address how to find the identifier corresponding to an observed post \cite{SSWTL17,ZZ21}. Third, blockchain-based approaches to misinformation mainly focus on data storage, verification, and trust assessment. They give limited attention to how observations of individual SNS posts can be linked to data on a blockchain \cite{WXJLH23,ASS21,FBSA25}.

The problem of identifying the source associated with an observed SNS post remains open independently of whether its content is true. Content-centric methods do not establish who posted the content in the observed post \cite{BA24,AHX25}. We formulate this problem as the post-centric NFT identification problem and propose a provenance model to address it.

\subsection{Contributions}
We propose a framework for identifying the NFT needed to verify the authenticity of an observed SNS post.\footnote{A patent application is pending for the post-centric authenticity verification system proposed in this paper.} This work makes three contributions.
\begin{itemize}
  \item We define the post-centric NFT identification problem and propose a post-centric provenance model that extends provenance management from content to posts. Based on this model, we develop an SNS-linked NFT identification system that finds the NFT corresponding to an observed post.
  \item We design an environment-bound NFT with an immutable Provenance Domain that stores post provenance. The design links the content to its posting environment so that a verifier can check its association with the legitimate poster.
  \item We evaluate environment-bound NFTs on the XDC Network mainnet. Across five conditions with 2,000 to 10,000 registered NFTs, the mean NFT lookup response time was 228\,ms.
\end{itemize}

\section{Preliminaries}
\subsection{Content Hashes}
We use a cryptographic hash function $H(\cdot)$ to identify digital content and define the hash of $content$ as $h=H(content)$. When several SNS users post the same content, $H(content)$ alone cannot identify the poster.

\subsection{NFTs and Smart Contracts}
NFTs are issued on a blockchain and have unique token identifiers. Smart contracts typically manage NFTs and provide functions for minting, transferring, and accessing metadata. Ethereum's ERC-721 standard supports on-chain management of token IDs, ownership, and related information.

NFT metadata can link a token to external data. For example, a content hash or Uniform Resource Identifier (URI) can associate the token with off-chain content and help trace that content's provenance. An NFT establishes the uniqueness of the token itself. Multiple NFTs can reference the same content, and third parties can register content they have no connection to. The link between the token and the associated data therefore needs to be designed carefully.

Third parties can publicly verify the state and execution of a smart contract, both of which are difficult to tamper with. We use NFTs primarily as identifiable on-chain tokens representing SNS post provenance. This gives each post an on-chain reference for authenticity verification while maintaining interoperability with existing NFT standards.

\section{Post-Centric NFT Identification Problem}
Identifying the corresponding NFT is a basic step in verifying the authenticity of an observed SNS post. In this paper, post authenticity concerns whether the poster and provenance can be verified. The factual accuracy of the content is a separate question.

SNS users typically encounter a post in their timeline and may have no prior knowledge of the corresponding token ID. NFT-based provenance systems, by contrast, generally assume that users can look up a specific token to verify the provenance or ownership of the associated content. We therefore define the problem of finding the NFT from the observed SNS post itself.

\begin{definition}[Post-Centric NFT Identification Problem]
Given a post $post=(platform, userID, content)$ observed on an SNS, the post-centric NFT identification problem is to identify the NFT $n$ needed to verify the authenticity of that post.
\end{definition}

Here, $platform$ denotes the SNS platform (e.g., X or Instagram), $userID$ is the poster's account identifier, and $content$ is the material included in the post (e.g., an image, video, or text). The NFT $n$ is recorded on a blockchain and linked to the post through its metadata.

The verifier starts with an observed post, whereas existing NFT-based provenance systems typically start with content or a token ID. Conventional models use the following direction of reference.
\begin{equation}
  \mathrm{NFT} \rightarrow \mathrm{content}
\end{equation}

Prior work has identified the need for a reverse lookup from content to the corresponding NFT \cite{SO25}. A lookup based on content alone cannot distinguish which account posted it or on which platform. The SNS setting requires the following direction of lookup.
\begin{equation}
  \mathrm{Post} \rightarrow \mathrm{NFT}
\end{equation}

A framework for verifying SNS posts therefore needs to use the platform, the poster's account, and the content to identify the NFT corresponding to the observed post.

\section{SNS-Linked NFT Identification System}
\subsection{Post-Centric Provenance Model}
The post-centric provenance model extends the unit of identification from content to the SNS post in Definition~1. It uses the combination of the platform, the poster's account, and the content to identify the NFT corresponding to an observed SNS post. We propose an environment-bound NFT to implement this model.

\subsection{Environment-Bound NFT}
\begin{figure}[t]
    \centering
    \includegraphics[width=0.4\textwidth]{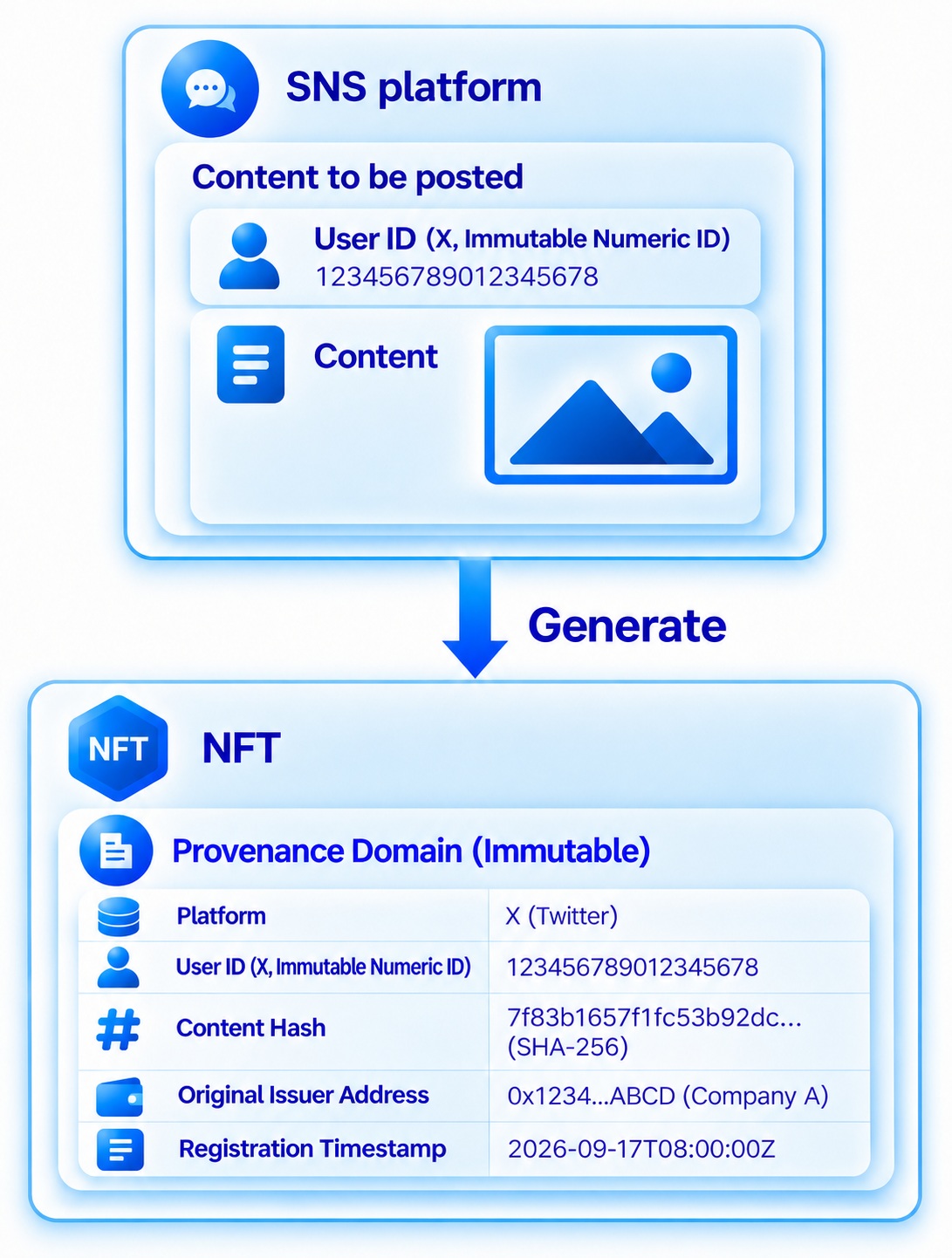}
    \caption{Conceptual structure of an environment-bound NFT.}
    \label{fig1}
\end{figure}

An environment-bound NFT binds content to the platform and account from which it was posted. Fig.~\ref{fig1} shows how an SNS post is linked to an environment-bound NFT.

An environment-bound NFT consists of an immutable Provenance Domain that records post provenance. The Provenance Domain contains $platform$, $userID$, $H(content)$, $issuer$, and $timestamp$. The fields $platform$ and $userID$ identify the posting environment of the legitimate post. The field $H(content)$ records the content hash, $issuer$ is the NFT issuer's blockchain address, and $timestamp$ is the registration time. These provenance fields are fixed at minting.

The SNS platform stores the content itself as part of the post. The NFT's Provenance Domain records the content hash $H(content)$ so the verifier can match the content. The same hash serves as the lookup key. Section~\ref{sec:procedure} describes how the verifier checks the candidates returned by the lookup.

\subsection{Whitelist-Based Poster Authentication}
An environment-bound NFT links a post to its poster. The NFT alone does not establish the authenticity of the SNS account, so an attacker could create an account resembling that of a legitimate user and mint an environment-bound NFT. We use whitelist-based poster authentication to mitigate this risk.

We assume that each applicant's identity is verified during whitelist registration using electronic identification (eID) or a similar method. Once an applicant's identity has been verified, the registration system retrieves the SNS account identifiers $(platform, userID)$ and the blockchain address $issuer$ for minting NFTs, both supplied by the applicant. The system associates the account with the address and records the association in the whitelist.

The smart contract maintains the whitelist. Posters can choose whether to publish facial images or profile attributes and which information to disclose. Verifiers can use the disclosed information to check the poster's profile. The system treats whitelisted posters as authenticated and uses environment-bound NFTs to verify post provenance.

\subsection{Entities}
\begin{figure}[t]
    \centering
    \includegraphics[width=0.45\textwidth]{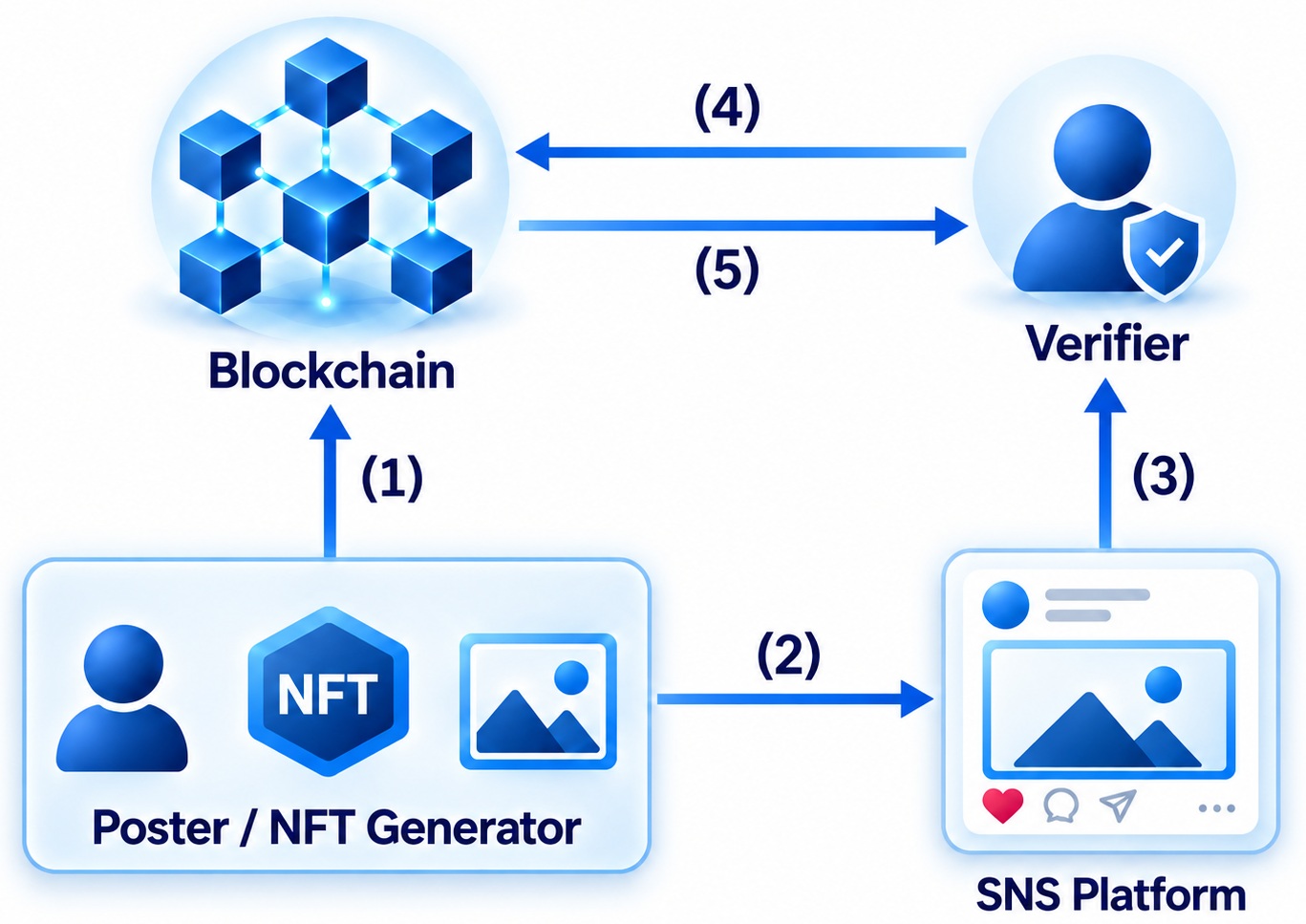}
    \caption{Overview of the SNS-linked NFT identification system.}
    \label{fig2}
\end{figure}

Fig.~\ref{fig2} shows the SNS-linked NFT identification system. It has five components.
\begin{itemize}
  \item \textit{Poster.} The user who publishes a post containing the content on an SNS.
  \item \textit{NFT Generator.} The component that takes the planned content $content$ and posting environment $(platform,userID)$ as inputs and computes the content hash $H(content)$. It supplies the posting environment and content hash when asking the smart contract to mint an environment-bound NFT. The smart contract manages the minted NFT on the blockchain.
  \item \textit{Blockchain.} The distributed ledger that stores the minted NFTs. It makes the NFTs difficult to alter and allows anyone to verify them. It also holds the whitelist of registered posters.
  \item \textit{SNS Platform.} The service on which the poster publishes the content.
  \item \textit{Verifier.} The party that checks the environment-bound NFT associated with a post to determine its poster and provenance.
\end{itemize}

\begin{table}[t]
\centering
\caption{Four cases in the threat model}
\label{tab1}
\small
\begin{tabular}{c|c|c}
\hline
Attacker's & Repost linked to & Mint and use \\
whitelist status & a legitimate NFT & an attacker's NFT \\
\hline
Unregistered &
Case 1 &
Case 2 \\
\hline
Registered &
Case 3 &
Case 4 \\
\hline
\end{tabular}
\end{table}

\subsection{Threat Model}
We consider an attacker who posts content created or circulated by others, or content modified or produced through editing or generative AI, as their own. The attacker uses an SNS account they have access to. In Cases 1 and 3 (Table~\ref{tab1}), the attacker uses their own SNS account to repost content associated with a legitimate NFT. In Case 2, an unregistered attacker mints their own NFT through a separate contract. In Case 4, a whitelisted attacker uses their registered SNS account and issuer address to mint their own NFT through the proposed system's contract. The goal of this study is to identify the poster and provenance of an observed SNS post. The factual accuracy of the content is outside its scope.

Table~\ref{tab1} distinguishes four cases according to (i) whether the attacker merely reposts content associated with a legitimate NFT or mints and uses an NFT they minted, and (ii) whether the attacker is on the whitelist.

We assume that the attacker cannot tamper with the blockchain or manipulate the smart contract's execution. Under this assumption, the integrity of on-chain records and the results of smart contract execution can be trusted.

\subsection{Procedure}\label{sec:procedure}
Fig.~\ref{fig2} illustrates the following steps.

\begin{enumerate}
  \item The poster selects the content to publish and computes its hash $H(content)$. The poster sends the posting environment $(platform, userID)$ and $H(content)$ to a smart contract on a public blockchain such as the XDC Network to request an environment-bound NFT. The contract checks whether the sender address of the minting transaction matches the issuer address registered for that SNS account in the whitelist. If the addresses match, the contract mints the NFT and records the sender address as $issuer$ in the Provenance Domain.
  \item The poster publishes the content used to mint the environment-bound NFT on the SNS.
  \item A third party acting as the verifier selects an SNS post to verify and obtains $(platform, userID, content)$ from the post.
  \item The verifier checks whether the pair consisting of $platform$ and $userID$ from Step~3 is on the whitelist. If the account is unregistered, the verifier treats the poster as unauthenticated and stops before performing an NFT lookup. Otherwise, the verifier computes the content hash $H(content)$ and sends a lookup request to the smart contract using the hash as the key. The lookup covers only environment-bound NFTs minted by the proposed system's contract under Step~1. Each environment-bound NFT stores $(platform, userID, H(content))$ as the post-identification information.
  \item In response to the request in Step~4, the smart contract returns the candidate environment-bound NFTs matching the lookup key. The verifier compares the $platform$ and $userID$ fields of each candidate with the corresponding values obtained in Step~3. If exactly one candidate matches, the verifier confirms the association between the post and the provenance recorded in that NFT. If no candidates match, the verifier cannot confirm the association. If multiple candidates match, the verifier cannot identify a unique NFT. Steps~4 and~5 yield the following results for the four cases in Table~\ref{tab1}.
    \begin{enumerate}
      \item The poster is not on the whitelist. The verifier treats the poster as unauthenticated and stops at Step~4 without looking up or comparing any NFTs (Cases 1 and 2).
      \item When content associated with a legitimate NFT is reposted from another whitelisted SNS account, that account passes the whitelist check in Step~4. If the content hash also matches, the legitimate NFT is returned as a candidate in Step~5. The verifier cannot confirm an association between the repost and the legitimate NFT because the repost's $(platform, userID)$ differs from the original post's $(platform, userID)$ recorded in the legitimate NFT (Case 3).
      \item A whitelisted poster who uses an NFT they minted is treated as authenticated. If the NFT minted by the attacker is the only candidate that meets the matching criteria in Step~5, the verifier can confirm the association between the post and the provenance recorded in the NFT. The result does not establish the legitimacy of the post's content or purpose (Case 4).
    \end{enumerate}
\end{enumerate}

\section{Experiments}
\subsection{Objective}
We evaluate the performance and operating cost of the proposed method. We measure the NFT lookup response time and the transaction fees for deploying the smart contract and minting environment-bound NFTs. The evaluation excludes whitelist-based poster authentication.

\subsection{Experimental Environment}
We built a prototype on the mainnet of the XDC Network, a public layer-1 blockchain compatible with the Ethereum Virtual Machine (EVM). The prototype uses a smart contract to mint, manage, and look up environment-bound NFTs. The proposed method uses $(platform, userID, H(content))$ to identify posts. In the experiments, we measured the response time for NFT lookups keyed by $H(content)$. The prototype computes the content hash $H(content)$ using SHA-256.

We evaluated the basic case in which each content hash is associated with a single NFT. The evaluation therefore excludes candidate selection when multiple NFTs share a content hash.

The deployed smart contract manages the minted NFTs and makes them retrievable by content hash.

We measure the response time from sending a lookup request to receiving the corresponding NFT information. We calculate transaction fees in XDC from the gas consumed when deploying the smart contract and minting environment-bound NFTs. We convert these fees to U.S. dollars (USD) using the exchange rate at the time of the experiments in late August 2026 (1~XDC = 0.0276~USD).

\subsection{Experimental Setup}\label{sec:experimental-setup}
We registered environment-bound NFTs on the blockchain before running the lookups and increased the number of registrations in steps up to 10,000. We modeled posts on X, using $platform$ to identify X and storing $userID$ as a 64-bit user identifier. We used content and user identifiers created to simulate posts on X.

To perform a lookup, the system first computes $H(content)$ from the input post and uses it as the key. The smart contract looks up the environment-bound NFT matching the key and returns the corresponding token information.

We define the NFT lookup response time as the interval between sending the request and receiving the result. We increased the number of registered NFTs from 2,000 to 10,000 in increments of 2,000. We ran 100 trials per condition and computed the mean response time to assess the effect of the number of registrations.

The implementation associates one NFT with each content hash and uses the hash as the key in a mapping to the corresponding NFT information. The mapping lookup takes $O(1)$ time in theory, regardless of the total number of registered NFTs. We therefore expect the NFT lookup response time to remain roughly constant as the number of registrations increases.

\begin{figure}[t]
    \centering
    \includegraphics[width=0.48\textwidth]{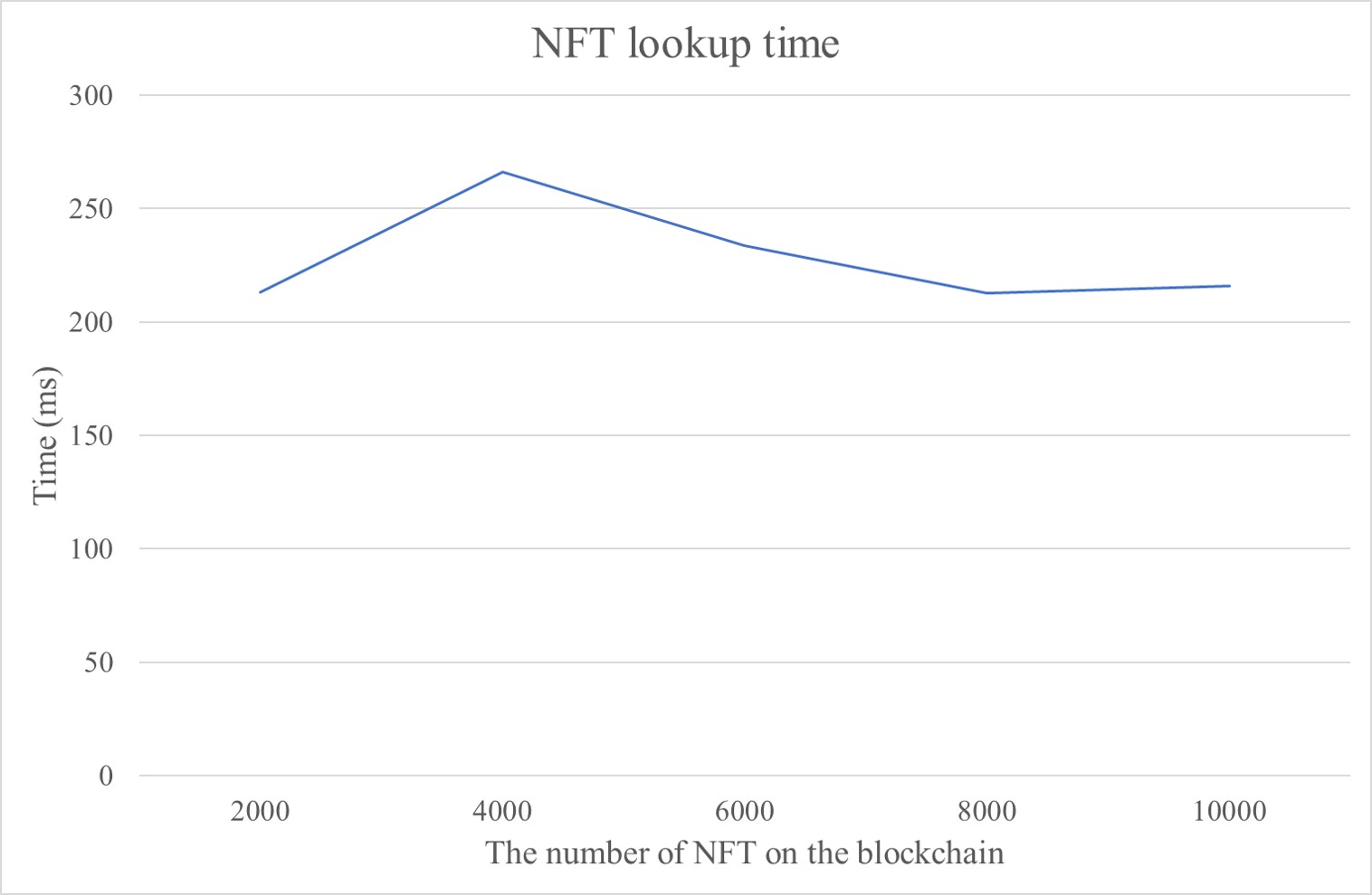}
    \caption{Mean NFT lookup response time.}
    \label{fig3}
\end{figure}

\subsection{Results}
\subsubsection{NFT Lookup Response Time}
Fig.~\ref{fig3} shows the mean NFT lookup response time at each registration count. The mean across the five conditions, ranging from 2,000 to 10,000 registered NFTs, was 228\,ms. The response time did not increase consistently with the registration count.

The measured response time includes the smart contract lookup, communication between the verifier and the XDC mainnet, and the node's response time.

\subsubsection{Transaction Fees}
We implemented the proposed method on the XDC mainnet and measured the transaction fees for deploying the smart contract and minting environment-bound NFTs. Deployment cost 0.051~XDC (about 0.0014~USD), and minting cost a mean of 0.0014~XDC (about 0.00004~USD) per NFT. These minting fees suggest that issuing NFTs for many SNS posts would carry a relatively low cost. The lookup is read-only, so SNS users and verifiers incur no transaction fee for performing it during verification.


\section{Discussion}
\subsection{Security}
The proposed method combines provenance identification through environment-bound NFTs with whitelist-based poster authentication. If the attacker is not on the whitelist (Cases 1 and 2), the verifier treats the poster as unauthenticated and performs neither NFT lookup nor matching. In Case 3, the legitimate NFT associated with the original post may be returned as a candidate. The repost's $(platform, userID)$ differs from the original post's $(platform, userID)$ recorded in the legitimate NFT, so the verifier cannot confirm an association between the repost and that NFT.

When a whitelisted attacker uses an NFT they minted (Case 4), the method alone has difficulty determining whether the post was made for an improper purpose. The NFT records the posting environment and provenance. If identity verification at registration is reliable and misconduct is identified by other means, it is likely that the poster can be traced. Although the method has limited ability to detect misconduct in advance in Case 4, making the poster easier to trace may deter improper posts.

\subsection{Efficiency}
The mean NFT lookup response time was 228\,ms across five conditions with 2,000 to 10,000 registered NFTs. There was no consistent increase in response time as the registration count rose. This result is consistent with the $O(1)$ mapping lookup described in Section~\ref{sec:experimental-setup}. The mean fee for minting an environment-bound NFT was 0.0014~XDC.

\subsection{Limitations}
The proposed method can verify the association between an SNS post and the provenance recorded in an NFT. It has several limitations.

First, the method assumes that an environment-bound NFT is minted when content is posted. It cannot be applied to existing content or earlier posts for which no NFT was issued. Deployment therefore requires posters to participate in advance and adopt the minting process.

Second, the user ID and platform information included in the post-identification information do not by themselves protect against account impersonation or weaknesses in ID management. Whitelist-based poster authentication helps mitigate this problem, but its effectiveness depends on the reliability of identity verification during registration.

Third, minor edits or format conversions, such as resizing, compression, and cropping, can change the content hash. The method may then have difficulty recognizing the content as the same. We plan to address this limitation using a robust hashing method \cite{YMO25}.

Fourth, the method addresses post authenticity in terms of the poster and provenance. It does not guarantee that the content is factually accurate. Countering misinformation therefore requires combining the method with other techniques for analyzing content and its social context.

Fifth, the experiment evaluates basic lookup performance with one NFT per content hash. On an SNS, multiple users can post the same content, so several NFTs can share the same content hash. Implementing and evaluating the matching procedure in Step~5 for this case remain open tasks. When a single SNS account posts the same content more than once, the posts have identical values of $(platform, userID, H(content))$. The current identification scheme cannot distinguish those posts.

\section{Conclusion}
We defined the post-centric NFT identification problem as finding the NFT corresponding to an observed SNS post. To address this problem, we proposed a post-centric provenance model and an environment-bound NFT. The NFT uses an immutable Provenance Domain to store post provenance.

We implemented and evaluated environment-bound NFTs on the XDC Network mainnet. The mean NFT lookup response time was 228\,ms across five conditions with 2,000 to 10,000 registered NFTs. Future work will consider extensions to digital content distribution, including the transfer and sale of environment-bound NFTs.

\subsection*{Author Contributions}
Both authors contributed equally to this work.

\subsection*{Conflict of Interest}
Kazumasa Omote is a director and the chief technology officer (CTO) of Social Path Co., Ltd. The company was involved in conceiving and designing the study. The empirical analysis, evaluation design, interpretation of the results, and manuscript preparation were carried out independently at the university. The study received no funding from the company.

\section*{Acknowledgment}
This work was supported by the Japan Society for the Promotion of Science (JSPS) KAKENHI Grant Number JP25H01106. We also received technical support from SBI XDC Network APAC Co., Ltd.

\bibliographystyle{IEEEtran}
\bibliography{icict27_ref}

\end{document}